\documentclass[conference]{IEEEtran}
\usepackage{cite}
\usepackage{amsmath,amssymb,amsfonts}
\usepackage{array}
\usepackage{booktabs}
\usepackage{tabularx}
\usepackage{textcomp}

\newcolumntype{Y}{>{\raggedright\arraybackslash}X}
\def\BibTeX{{\rm B\kern-.05em{\sc i\kern-.025em b}\kern-.08em
    T\kern-.1667em\lower.7ex\hbox{E}\kern-.125emX}}

\begin{document}

\title{Time-Varying Propagation Graph Construction for Semantic Model Dissemination}

\author{\IEEEauthorblockN{Xiujuan Xu, Yifan Lyu, Guanghui Li, and Zhehuan Zhao}
\IEEEauthorblockA{\textit{Dalian University of Technology}\\
Dalian, China\\
\texttt{xjxu@dlut.edu.cn, lyuyifan@mail.dlut.edu.cn}\\
\texttt{643697293@mail.dlut.edu.cn, z.zhao@dlut.edu.cn}}}

\maketitle

\begin{abstract}
Semantic-native wireless networks disseminate model slices and knowledge increments across heterogeneous nodes, intermittent links, and evolving tasks. Delivery is useful only when the receiver can merge the object and apply it before the task changes. Conventional graphs capture connectivity, capacity, and delay; semantic model dissemination also requires compatibility, freshness, and receiver readiness. This review integrates temporal networks, time-varying graphs, delay-tolerant networking, semantic communication, and age-of-information studies into a time-varying propagation graph (TVPG) for slice scheduling, relay choice, cooperative caching, and protocol adaptation.
\end{abstract}

\begin{IEEEkeywords}
semantic communication, time-varying propagation graph construction, semantic model dissemination, protocol orchestration
\end{IEEEkeywords}

\section{Motivation and Semantic Gaps}

Semantic-native wireless networking shifts transmission from bit sequences to usable semantic updates. A node may receive a model slice, a knowledge-base increment, or a version digest, yet the update remains unusable when prerequisite context is absent or the task has changed. Dissemination depends on topology, channel resources, cache state, semantic compatibility, model version, and task age.

Temporal variation makes graph representation part of the modelling problem. A path is valid only when contacts appear in causal order. Temporal-network and TVG studies formalise temporal reachability and dynamic graph functions \cite{holme2012temporal,nicosia2013metrics,casteigts2012tvg}. DTN and space-network studies add contact windows, storage, capacity, link attributes, and time-expanded routing \cite{jain2004dtnrouting,zhang2020tvgspace,li2022eteg,han2023leotopology}.

G{\"u}nd{\"u}z et al. and Chaccour et al. shift communication objectives from bit fidelity to task-valid usefulness \cite{gunduz2023beyondbits,chaccour2025lessdata}. Yates et al. explain why freshness must enter node state \cite{yates2021aoi}. Gao et al. connect semantic age and semantic importance with intermittent delivery in space DTNs \cite{gao2024semanticltp,gao2024semanticbundle}. The modelling target shifts from reachability to semantic feasibility.

Static metrics change when edges are time-stamped. Degree becomes contact frequency, betweenness becomes participation in time-respecting paths, and connectivity becomes temporal reachability \cite{holme2012temporal}. Aggregated graphs support resource summaries but lose contact order. Time-expanded, contact, and weighted spatiotemporal graphs encode waiting, storage, link attributes, and bounded-delay transfer, yet they lack semantic compatibility and freshness as first-class graph variables. TVPG is a semantic-feasibility layer over TVG/contact graphs, asking whether a delivered object can be merged and used before expiry.

The reviewed literature supplies complementary pieces. Temporal graphs give causal reachability, DTN graphs add contact-window resources, semantic communication defines task usefulness, and AoI gives a freshness variable. TVPG combines these pieces at edge and path level, so model dissemination can be judged by time order, capacity, compatibility, and freshness in the same graph.

\section{TVPG Construction}

TVPG starts from the TVG notation, which represents dynamic networks through lifetime, presence, and latency functions \cite{casteigts2012tvg}. Extending this notation gives
\begin{equation}
G_s=(V,E,\mathcal{T},\rho,\zeta,C,S,M,U),
\label{eq:semantic-tvg}
\end{equation}
where $\rho$ marks edge presence, $\zeta$ gives transfer latency, $C$ records link capacity, $S$ stores node semantic state, $M$ records semantic compatibility, and $U$ gives task utility.

For semantic object $p$, edge $(i,j)$ is effective only when the contact is active, the window carries the slice, node $j$ can merge $p$, and the object remains useful at arrival. Compatibility can be estimated without full inference by $m_{ij}^{p}=w_1J(\hat k_j,r_p)+w_2e^{-\gamma d(v_j,v_p)}+w_3b_j-w_4\hat L_{j,p}$. Here $J(\hat k_j,r_p)$ is knowledge-overlap between a compact summary and the object requirement, $d(v_j,v_p)$ is version distance, $b_j$ is readiness, and $\hat L_{j,p}$ is a probe loss or historical merge-failure proxy. Freshness can be represented by $a_p(t)=t-t_p^{gen}$ and task utility by $u_p(t)=u_p^0e^{-\lambda_pa_p(t)}$. The indicator $\chi_{ij}^{p}(t)$ is one only when $\rho_{ij}(t)=1$, $B_p\le \bar C_{ij}(t)$, $m_{ij}^{p}(t)\ge\theta_p$, and $a_p(t+\zeta_{ij})\le A_p$. These constraints bind contact-window capacity to task usefulness \cite{jain2004dtnrouting,zhang2020tvgspace,li2022eteg,han2023leotopology,gunduz2023beyondbits,yates2021aoi,gao2024semanticltp}.

\begin{table}[!t]
\caption{TVPG Variables and Practical Measurements}
\label{tab:variables}
\centering
\scriptsize
\setlength{\tabcolsep}{2pt}
\renewcommand{\arraystretch}{0.96}
\begin{tabularx}{\columnwidth}{@{}p{0.18\columnwidth}YY@{}}
\toprule
\textbf{Variable} & \textbf{Measurement} & \textbf{Use} \\
\midrule
$C,\rho,\zeta$ & contact schedule, rate, delay & capacity feasibility \\
$S$ & version digest, cache, sketches & receiver readiness \\
$M$ & overlap, version distance, probe loss & merge compatibility \\
$U$ & task value and semantic age decay & expiry and priority \\
\bottomrule
\end{tabularx}
\end{table}

\section{State Migration and Semantic Feasible Paths}

Node state migration makes semantic flow continuity computable. A compact state vector for node $i$ is $x_i(t)=[v_i,k_i,b_i,q_i,a_i]$, denoting model version, knowledge summary, readiness, cache state, and semantic age. Raw parameters and private samples cannot be exchanged at every contact. Nodes advertise summaries $\sigma_i(t)=[h(v_i),\hat k_i,\hat d_i,q_i,b_i,a_i]$, where $h(v_i)$ is a version digest, $\hat k_i$ and $\hat d_i$ are knowledge and dependency sketches, and $q_i$ is cache availability. After receiving $p$, node $j$ updates as $x_j(t^+)=F_j(x_j(t^-),p,\sigma_i(t^-))$. Readiness increases only when dependencies are present and local knowledge can absorb the slice. It decays under task change, stale versions, or cache replacement.

A semantic feasible path for object $p$ is time-respecting and also satisfies capacity, compatibility, dependency, and freshness constraints. For $P=((e_\ell,t_\ell))_{\ell=1}^{L}$,
\begin{equation}
P\in\mathcal{P}_{s,d}^{p}\Leftrightarrow
\begin{cases}
t_{\ell+1}\ge t_\ell+\zeta_{e_\ell}(t_\ell),\\
\chi_{e_\ell}^{p}(t_\ell)=1,\quad \ell=1,\ldots,L.
\end{cases}
\label{eq:semantic-path}
\end{equation}
The first line is the time-respecting condition in temporal networks \cite{holme2012temporal,nicosia2013metrics}. The second line adds semantic feasibility. TVPG construction scans contacts in time order, exchanges $\sigma_i(t)$, computes $\chi_{ij}^{p}(t)$, runs label-setting search over feasible contacts, and applies $F_j$ after accepted transfers. If $Q$ active contacts, $P$ objects, and sketch dimension $d$ are used, sparse construction costs $O(PdQ)$ for compatibility checks and $O(PQ\log |V|)$ for path search. This avoids the $O(P|\mathcal{T}||V|^2d)$ cost of a dense compatibility tensor.

\section{Indicators and Evidence}

\begin{table}[!t]
\caption{Graph Indicators, Actions, and Validation Evidence}
\label{tab:indicators}
\centering
\scriptsize
\setlength{\tabcolsep}{1.8pt}
\renewcommand{\arraystretch}{0.96}
\begin{tabularx}{\columnwidth}{@{}>{\raggedright\arraybackslash}p{0.24\columnwidth}YY@{}}
\toprule
\textbf{Indicator} & \textbf{Action} & \textbf{Evidence or Test} \\
\midrule
Semantic effective capacity & Slice scheduling & Compare with capacity-only contact graph \\
Semantic temporal betweenness & Relay selection & Compare with earliest-arrival TVG routing \\
Semantic age & Update triggering & S-LTP reduces AoSI/AoI in simulation \cite{gao2024semanticltp} \\
Semantic importance & Bundle or slice priority & BP/LTP cross-layer delivery improves goodput \cite{gao2024semanticbundle} \\
Task-weighted coverage & Multicast and caching & Ablate compatibility and freshness filters \\
\bottomrule
\end{tabularx}
\end{table}

Semantic LTP reports average AoSI and AoI reductions of 62.24\% and 64.52\% over conventional LTP-ARQ with CRC. The semantic-aware BP/LTP design reports goodput improvement from about 50\% to 70\% against the current bundle delivery mechanism under bad channel conditions \cite{gao2024semanticltp,gao2024semanticbundle}. These results support freshness- and importance-aware delivery decisions.

Direct evaluation should compare earliest-arrival TVG, capacity-only contact graph, DTN routing, and TVPG ablations, using semantic delivery ratio, task-weighted utility, arrival age, forwarding overhead, and summary overhead. The ablations should remove compatibility, freshness, and readiness in turn. This separates the gain from temporal ordering, link capacity, and receiver-side semantic state.

\section{Conclusions and Open Problems}

TVPG should use contact sequences as the primary topology because causal order determines reachability. Capacity, cache state, compatibility, and freshness must be tested on the same contact window because physical delivery does not imply semantic usability. Equations (\ref{eq:semantic-tvg}) and (\ref{eq:semantic-path}) define a modelling layer for routing, caching, and update decisions with receiver-side usability conditions.

Three issues remain open. First, the weights and thresholds in $m_{ij}^{p}(t)$ must be calibrated from model version, knowledge overlap, and task loss while staying lighter than full model inference. Second, summaries $\sigma_i(t)$ must be privacy-preserving and accurate enough to avoid false compatibility decisions. Third, path algorithms must handle contact churn, cache limits, and slice dependencies without full time-expanded graph recomputation after each state change. These issues define the boundary between a descriptive propagation graph and a deployable protocol interface. A practical implementation should update summaries only at contact events, maintain feasible labels incrementally, and expose the resulting indicators to routing, caching, and slice-selection modules.

\section*{Acknowledgment}

This work was supported in part by the National Key R\&D Program of China under Grant 2025YFF0514800.

\bibliographystyle{IEEEtran}
\bibliography{references}

@article{holme2012temporal,
  author  = {Holme, Petter and Saram{\"a}ki, Jari},
  title   = {Temporal Networks},
  journal = {Physics Reports},
  year    = {2012},
  volume  = {519},
  number  = {3},
  pages   = {97--125},
  doi     = {10.1016/j.physrep.2012.03.001}
}

@article{casteigts2012tvg,
  author  = {Casteigts, Arnaud and Flocchini, Paola and Quattrociocchi, Walter and Santoro, Nicola},
  title   = {Time-Varying Graphs and Dynamic Networks},
  journal = {International Journal of Parallel, Emergent and Distributed Systems},
  year    = {2012},
  volume  = {27},
  number  = {5},
  pages   = {387--408},
  doi     = {10.1080/17445760.2012.668546}
}

@incollection{nicosia2013metrics,
  author    = {Nicosia, Vincenzo and Tang, John and Mascolo, Cecilia and Musolesi, Mirco and Russo, Giovanni and Latora, Vito},
  title     = {Graph Metrics for Temporal Networks},
  booktitle = {Temporal Networks},
  series    = {Understanding Complex Systems},
  publisher = {Springer Berlin Heidelberg},
  year      = {2013},
  pages     = {15--40},
  doi       = {10.1007/978-3-642-36461-7_2}
}

@article{jain2004dtnrouting,
  author  = {Jain, Sushant and Fall, Kevin and Patra, Rabin},
  title   = {Routing in a Delay Tolerant Network},
  journal = {SIGCOMM Computer Communication Review},
  year    = {2004},
  volume  = {34},
  number  = {4},
  pages   = {145--158},
  doi     = {10.1145/1030194.1015484}
}

@article{zhang2020tvgspace,
  author  = {Zhang, Tao and Li, Jiandong and Li, Hongyan and Zhang, Shun and Wang, Peng and Shen, Haiying},
  title   = {Application of Time-Varying Graph Theory over the Space Information Networks},
  journal = {IEEE Network},
  year    = {2020},
  volume  = {34},
  number  = {2},
  pages   = {179--185},
  doi     = {10.1109/MNET.001.1900245}
}

@article{li2022eteg,
  author  = {Li, Jiandong and Wang, Peng and Li, Hongyan and Shi, Keyi},
  title   = {Enhanced Time-Expanded Graph for Space Information Network Modeling},
  journal = {Science China Information Sciences},
  year    = {2022},
  volume  = {65},
  number  = {9},
  pages   = {192301},
  doi     = {10.1007/s11432-020-3202-2}
}

@article{han2023leotopology,
  author  = {Han, Zhenzhen and Xu, Chuan and Zhao, Guofeng and Wang, Shanshan and Cheng, Kefei and Yu, Shui},
  title   = {Time-Varying Topology Model for Dynamic Routing in {LEO} Satellite Constellation Networks},
  journal = {IEEE Transactions on Vehicular Technology},
  year    = {2023},
  volume  = {72},
  number  = {3},
  pages   = {3440--3454},
  doi     = {10.1109/TVT.2022.3217952}
}

@article{gunduz2023beyondbits,
  author  = {G{\"u}nd{\"u}z, Deniz and Qin, Zhijin and Aguerri, Inaki Estella and Dhillon, Harpreet S. and Yang, Zhaohui and Yener, Aylin and Wong, Kai Kit and Chae, Chan-Byoung},
  title   = {Beyond Transmitting Bits: Context, Semantics, and Task-Oriented Communications},
  journal = {IEEE Journal on Selected Areas in Communications},
  year    = {2023},
  volume  = {41},
  number  = {1},
  pages   = {5--41},
  doi     = {10.1109/JSAC.2022.3223408}
}

@article{chaccour2025lessdata,
  author  = {Chaccour, Christina and Saad, Walid and Debbah, Merouane and Han, Zhu and Poor, H. Vincent},
  title   = {Less Data, More Knowledge: Building Next-Generation Semantic Communication Networks},
  journal = {IEEE Communications Surveys \& Tutorials},
  year    = {2025},
  volume  = {27},
  number  = {1},
  pages   = {37--76},
  doi     = {10.1109/COMST.2024.3412852}
}

@article{yates2021aoi,
  author  = {Yates, Roy D. and Sun, Yin and Brown, D. Richard and Kaul, Sanjit K. and Modiano, Eytan and Ulukus, Sennur},
  title   = {Age of Information: An Introduction and Survey},
  journal = {IEEE Journal on Selected Areas in Communications},
  year    = {2021},
  volume  = {39},
  number  = {5},
  pages   = {1183--1210},
  doi     = {10.1109/JSAC.2021.3065072}
}

@article{gao2024semanticltp,
  author  = {Gao, Ronghao and Li, Yue and Xu, Yunlai and Zhang, Qinyu and Yang, Zhihua},
  title   = {Semantic {LTP}: An Age-Optimal Bundle Delivery Mechanism in Space Disruption-Tolerant Networks},
  journal = {IEEE Journal on Selected Areas in Communications},
  year    = {2024},
  volume  = {42},
  number  = {5},
  pages   = {1159--1174},
  doi     = {10.1109/JSAC.2024.3365872}
}

@article{gao2024semanticbundle,
  author  = {Gao, Ronghao and Li, Yue and Zhang, Qinyu and Yang, Zhihua},
  title   = {Semantic-Aware Bundle Delivery in Space Disruption-Tolerant Networks via Cross-Layer Design on {BP} and {LTP}},
  journal = {IEEE Transactions on Mobile Computing},
  year    = {2024},
  volume  = {23},
  number  = {9},
  pages   = {8742--8756},
  doi     = {10.1109/TMC.2024.3351428}
}

\end{document}